\pdfoutput=1
\documentclass[sigconf,natbib=true,nonacm]{acmart}

\AtBeginDocument{%
  }

\usepackage{bm}
\usepackage{microtype}
\usepackage{colortbl}
\usepackage{balance}

\newcommand{\method}{\textsc{Angle-OT}}

\newcommand{\sphere}{\mathbb{S}^{d-1}}

\newcommand{\Qset}{\mathcal{Q}}
\newcommand{\Qcal}{Q_{\mathrm{cal}}}
\newcommand{\Qval}{Q_{\mathrm{val}}}

\newcommand{\reff}{\operatorname{r_{eff}}}
\newcommand{\normop}{\operatorname{normalize}}
\newcommand{\med}{\operatorname{med}}
\newcommand{\Var}{\operatorname{Var}}
\newcommand{\Cov}{\operatorname{Cov}}
\newcommand{\Std}{\operatorname{Std}}
\newcommand{\tr}{\operatorname{tr}}
\newcommand{\Tmonge}{\bm{T}_{\mathrm{Monge}}}

\newcommand{\best}[1]{\textbf{#1}}
\newcommand{\second}[1]{\underline{#1}}

\definecolor{oursbg}{HTML}{ECFDF5}
\definecolor{sumrowbg}{HTML}{F8FAFC}
\definecolor{plugbg}{HTML}{ECFDF5}
\definecolor{gaincol}{HTML}{065F46}
\definecolor{dropcol}{HTML}{991B1B}
\newcommand{\gain}[1]{\textcolor{gaincol}{\scriptsize\textbf{+#1}}}

\begin{document}

\title{Why Closing the Modality Gap Hurts Cross-Modal Retrieval}

\settopmatter{authorsperrow=2,printfolios=true}

\author{Congwen Liang}
\affiliation{%
  \institution{Hunan University}
  \city{Changsha}
  \country{China}
}
\email{LDArubyDBU@hnu.edu.cn}

\author{Yaoyu Jiang}
\affiliation{%
  \institution{Hunan University}
  \city{Changsha}
  \country{China}
}
\email{yaoyujiang@hnu.edu.cn}

\author{Richard McCreadie}
\affiliation{%
  \institution{University of Glasgow}
  \city{Glasgow}
  \country{United Kingdom}
}
\email{Richard.McCreadie@glasgow.ac.uk}

\author{Zijun Long}
\authornote{Corresponding author.}
\affiliation{%
  \institution{Hunan University}
  \city{Changsha}
  \country{China}
}
\email{longzijun@hnu.edu.cn}

\renewcommand{\shortauthors}{Congwen Liang, Yaoyu Jiang, Richard McCreadie, and Zijun Long}

\begin{abstract}
Contrary to prevailing belief, a smaller modality gap is not better for cross-modal retrieval. In fact, closing it substantially hurts performance. At first glance, narrowing this gap seems natural, since cosine ranking suggests that pulling queries toward the target modality should strengthen query-target alignment. However, this intuition overlooks the severe harm of hubness, where generic items dominate top results across unrelated queries. Through an exact decomposition of cosine similarity, we show why small inter-modal angles let hubs overwhelm true targets. Shrinking the angle $\theta$ between query and collection mean directions injects a query-independent axial bias whose across-item variance scales with $\cos^2\theta$, giving generic central items a persistent score bonus that drowns out query-specific signals. Tracing performance across $\theta$ shows that aligning text and image mean directions drops average text-to-image Recall@10 from 50.94\% to 41.36\% over 15 settings, yet fixing $\theta$ at $90^\circ$ remains suboptimal because extreme upper-tail distractor scores shift the optimum across encoders and collections. Furthermore, composed and generative cross-modal retrieval methods suffer even more, as encoding reference or synthesized images with the collection encoder collapses $\theta$ to $12^\circ$ to $34^\circ$ and often drags accuracy below plain text search. We therefore propose \textsc{Angle-OT}, a training-free method that steers queries to the optimal angle and calibrates anisotropic query covariance via optimal transport, folding both into a single query vector without changing the encoder or index. Across 90 settings, \textsc{Angle-OT} lifts average text-to-image and image-to-text Recall@10 by 4.53 and 2.80 points, delivers 6- to 22-point gains on composed and generative tasks, and cuts top-1\% hub occupancy for generated queries by 64\%. Crucially, the exact same generated images switch from hurting dialogue search by 3.90 points before calibration to adding 4.55 points even over calibrated text, while quadrupling their net gain in composed search. Ultimately, our study offers a new paradigm for optimizing cross-modal retrieval. Rather than blindly closing the modality gap, we should calibrate its angle.
\end{abstract}



\maketitle

\section{Introduction}
\label{sec:intro}

\begin{figure}[!t]
\centering
\includegraphics[width=\columnwidth]{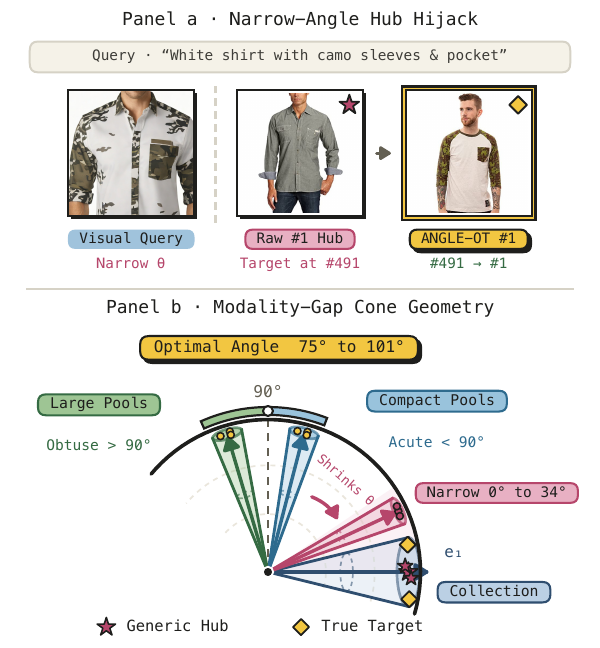}
\caption{Narrow-angle hub hijack and modality-gap cone geometry on $\sphere$. In Panel~a, a narrow-angle visual query for a camo-sleeve white shirt retrieves a generic plain-shirt hub at rank 1 while burying the true target at rank 491, which \method{} rescues directly to rank 1. In Panel~b, shrinking $\theta$ toward $0^\circ$ to $34^\circ$ around $\bm{e}_1$ inflates central hubs over distinctive targets, whereas \method{} steers queries to setting-specific optimal angles $\vartheta^*$ from $75^\circ$ to $101^\circ$ across compact and large pools.}
\label{fig:three_cone_discovery}
\end{figure}

Closing the modality gap does not improve cross-modal retrieval, and shrinking it too far actively degrades ranking quality. This conclusion runs counter to a natural expectation in representation learning. Modern vision-language encoders such as CLIP~\citep{radford2021clip}, BLIP~\citep{li2022blip}, and SigLIP~\citep{zhai2023siglip} map images and text onto a shared hypersphere and score candidates by cosine similarity, making the angular separation between queries and items central to retrieval. Because embeddings from different modalities cluster in distinct regions of this space~\citep{liang2022mindthegap}, prior work has largely viewed this separation as an alignment defect to be narrowed or eliminated~\citep{fahim2024modality,schrodi2025two,zhang2024connect}.

Yet treating smaller separation as inherently beneficial misses a critical geometric failure mode. When text queries are rigidly rotated so that their mean aligns with the image mean, all pairwise similarities among queries stay identical, yet average Recall@10 across 15 text-to-image benchmarks falls from 50.94\% to 41.36\%. Image-to-text retrieval suffers a symmetric decline from 77.29\% to 62.30\%. Inspecting the corrupted rankings reveals that a handful of generic items dominate the top results of unrelated queries, as illustrated in Figure~\ref{fig:three_cone_discovery}a, a classic manifestation of hubness~\citep{radovanovic2010hubs}. Existing studies typically treat hubness as a byproduct of high dimensionality and apply post-hoc score adjustments using collection-wide statistics~\citep{bogolin2022qbnorm,chowdhury2024nnn,conneau2018csls,wang2023dbnorm}, without investigating how inter-modal separation drives hubs in retrieval. This disconnect raises two fundamental questions. Why does narrowing the modality gap allow generic hubs to overwhelm true targets? And what angular placement of queries actually maximizes retrieval accuracy?

Decomposing the cosine score uncovers the exact mechanism behind this collapse. Because pretrained embeddings in each modality concentrate around a dominant direction~\citep{liang2022mindthegap,mu2018abtt}, every collection item possesses an intrinsic centrality measured by its alignment with the collection mean. Any query-item similarity then separates into a query-dependent semantic term and query-independent offsets, chief among them an axial component equal to item centrality multiplied by $\cos\theta$, where $\theta$ denotes the angle between the mean query and collection axes. As $\theta$ decreases, the variance of this shared offset grows in proportion to $\cos^2\theta$, as shown in Figure~\ref{fig:three_cone_discovery}b, inflating scores for central items uniformly across all queries. Controlled angular sweeps verify that this bias steadily erodes ranking quality. Across all 10 CLIP and SigLIP settings, shared axial bias surpasses query-specific variation between $41^\circ$ and $58^\circ$, multiplying the fraction of never-retrieved images on VisDial-2K with SigLIP over sixteenfold from 0.87\% to 14.58\%, while the less concentrated BLIP space stays below this crossover and avoids collapse. Applying the same angular contraction to real-photograph embeddings reproduces the failure without altering a single pixel, reducing SigLIP Recall@10 from 79.51\% to 70.88\% on VisDial-2K and from 57.56\% to 47.11\% on FashionIQ-Dial.

Because $\cos^2\theta$ vanishes at $90^\circ$, placing queries orthogonal to the collection mean might appear to resolve hubness while preserving semantic signals. Our full angular sweep shows that a fixed right angle still falls short. Merely rotating uncentered text queries to $90^\circ$ leaves a sideways bias from the query mean and edges Recall@10 down from 50.94\% to 48.71\%. Centering queries before steering them to $90^\circ$ removes both average biases and raises Recall@10 to 55.54\%, yet top-$K$ retrieval is governed by extreme upper-tail scores rather than mean behavior. Because central items compete differently in this upper tail depending on encoder anisotropy and corpus structure, the true optimal angle varies from $75^\circ$ to $101^\circ$ across our benchmarks. Although this setting-specific angle can be derived in closed form without supervision, native text and image queries rarely occupy it.

The consequences are far more acute in recent composed image retrieval~\citep{li2025ipcir,liu2021cirr} and generative retrieval~\citep{khan2025dbridge,long2025dar,wu2025visret,zhang2026adafuse} frameworks.\footnote{We use generative retrieval to denote retrieval with generated visual queries, distinct from document-identifier generation~\citep{tay2022dsi}.} Rather than querying solely from text, these pipelines pass reference or synthesized images through the same vision encoder used to index the collection. Sharing the visual encoder pulls queries deep inside the image cone, shrinking $\theta$ from the $60^\circ$ to $98^\circ$ range of plain text down to just $12^\circ$ to $34^\circ$ while also compressing query covariance. The resulting surge in axial bias allows the most frequently retrieved 1\% of images to occupy 24.48\% of all top-10 slots for generated queries, explaining why fusing generated images with their source text yields 47.04\% Recall@10 and underperforms the 50.94\% of text alone. More broadly, any retrieval pipeline that pulls queries toward the collection modality risks severe hub dominance unless its cone geometry is explicitly calibrated.

To correct this upstream geometry across native, composed, and generative search, we introduce \method{}, a training-free calibration scheme that folds two geometric steps into a single unit query vector. Stage 1 centers query embeddings and steers them to the setting-specific optimal polar angle, admitting a closed-form zero-label solution. Stage 2 applies a rotation-free optimal transport map to calibrate residual query covariance, damping overly spiky axes in native search and restoring collapsed semantic spread in visual queries. Because the final representation remains a single normalized vector, \method{} requires no per-item score tables, keeps both the pretrained encoder and nearest-neighbor index intact, and adds less than 0.1\,ms of query-side latency. Crucially, correcting cone geometry unlocks the complementary visual information hidden inside synthesized queries, flipping the exact same generated images in dialogue search from a 3.90-point loss into a 4.55-point gain over calibrated text while quadrupling their net contribution in composed search. Whereas post-hoc hubness reducers~\citep{bogolin2022qbnorm,chowdhury2024nnn,conneau2018csls,wang2023dbnorm} compensate for skewed rankings downstream while leaving malformed query cones untouched, \method{} eliminates the geometric root cause directly at query time and points to angular calibration as a principled foundation for cross-modal retrieval.

Our main contributions are summarized below.
\begin{itemize}
\item \textbf{Geometric Mechanism.} In Section~\ref{sec:mechanism}, we link the modality gap to hubness through an exact $\cos^2\theta$ decomposition, validate how ranking degrades across angles on text, generated, and real-photo queries, and show why each encoder and corpus admits a distinct optimal angle away from $90^\circ$.
\item \textbf{Single-Vector Calibration.} In Section~\ref{sec:method}, we introduce \method{}, a training-free two-stage method combining polar angle steering with rotation-free covariance transport inside a single query vector without index rebuilding or per-item statistics.
\item \textbf{Broad Empirical Validation.} Across 90 settings spanning three encoders and four diffusion architectures in Section~\ref{sec:exp}, \method{} improves native text-to-image and image-to-text Recall@10 by 4.53 and 2.80 points, yields 6- to 22-point gains across composed and generative benchmarks by turning synthesized images into consistent gains over calibrated text, and reduces top-1\% hub occupancy for generated queries by 64\%, supported by qualitative analyses in Section~\ref{sec:analysis}.
\end{itemize}

\section{Related Work}
\label{sec:related}

\textbf{Cross-Modal, Composed, and Generative Retrieval.}
Modern cross-modal retrieval maps images and text onto a shared hypersphere with pretrained encoders such as CLIP~\citep{radford2021clip}, BLIP~\citep{li2022blip}, and SigLIP~\citep{zhai2023siglip}, ranking items in either direction by cosine similarity. Interactive search extends this setup to multi-turn dialogues by summarizing user feedback into updated text queries~\citep{das2017visdial,lee2024plugir,levy2023chatir}. In composed image retrieval~\citep{liu2021cirr,wu2021fashioniq}, early methods map a reference image into pseudo-word tokens so search stays in the text space~\citep{baldrati2023searle,saito2023pic2word}, whereas recent pipelines synthesize an edited target image and fuse it with reference and text features~\citep{li2025ipcir}. Generative retrieval, distinct from autoregressive identifier generation~\citep{tay2022dsi}, applies a similar idea to text and dialogue search by rendering descriptions into visual queries, either replacing text directly~\citep{wu2025visret} or fusing generated images with text~\citep{khan2025dbridge,long2025dar,zhang2026adafuse}. Across these tasks, recent methods increasingly move queries toward or into the target modality to bridge cross-modal differences, without examining how the resulting narrow query-collection angle affects hubness.

\textbf{Modality Gap and Representation Anisotropy.}
Pretrained embeddings rarely fill the hypersphere uniformly. Instead, each modality concentrates within a narrow cone~\citep{ethayarajh2019contextual,mu2018abtt}, and image and text cones occupy distinct regions separated by a modality gap~\citep{liang2022mindthegap}. Most studies view this separation as an alignment flaw and propose training or post-processing strategies to reduce or close it~\citep{fahim2024modality,schrodi2025two,zhang2024connect}. Recently, \citet{sato2026gap} observed empirically that closing the modality gap in CLIP increases class-prediction skewness in zero-shot classification over fixed label sets. However, zero-shot classification over a small set of class prompts differs fundamentally from open-collection cross-modal retrieval, and the geometric mechanism linking inter-modal angles to retrieval hubness has not been analyzed. In contrast, we derive an exact cosine decomposition revealing how axial hub bias scales with the query-collection angle, show that neither closed angles nor a fixed $90^\circ$ angle is optimal for retrieval, and explain why shared visual encoding in composed and generative search triggers severe hub dominance.

\textbf{Hubness Mitigation and Optimal Transport.}
Hubness, where a few items appear among the nearest neighbors of many queries, has classically been attributed to high intrinsic dimensionality~\citep{dinu2015improving,radovanovic2010hubs}. Following this single perspective, existing cross-modal remedies treat hubness independently of the modality gap and apply post-hoc corrections. Subspace methods such as All-But-The-Top~\citep{mu2018abtt} strip top principal directions from embeddings, risking the loss of discriminative signal along dominant axes. Score normalization methods, including CSLS~\citep{conneau2018csls}, inverted softmax~\citep{smith2017offline}, QB-Norm~\citep{bogolin2022qbnorm}, DBNorm~\citep{wang2023dbnorm}, and NNN~\citep{chowdhury2024nnn}, penalize candidate scores using query-bank or neighbor statistics. While useful as downstream patches, these methods require collection-scale score tables or neighbor lookups at query time, breaking single-vector index compatibility and sometimes penalizing valid neighbors around reference images. We instead tackle hubness from an entirely different perspective rooted in the modality gap, combining polar angle calibration with closed-form Bures-Wasserstein covariance transport~\citep{bhatia2019bures,peyre2019computational} inside a single unit query vector while keeping the collection and vector indexes untouched.
\section{Why a Smaller Modality Gap Breeds Hubs}
\label{sec:mechanism}
\label{sec:twocone}

We analyze how narrowing the modality gap creates hubs, why a fixed $90^\circ$ angle falls short, and why query covariance matters beyond angle. Throughout, our 15 settings span five dialogue-retrieval benchmarks across BLIP, CLIP-L/14, and SigLIP. Adding MSCOCO-5K yields 18 text-to-image settings, with VisDial-2K, FashionIQ-Dial, and MSCOCO-5K forming three paired corpora for bidirectional search in Section~\ref{sec:exp}.

\subsection{Cone Anisotropy and Modality-Gap Angles}
\label{subsec:angles}

Cross-modal retrieval embeds queries $\Qset = \{\bm{q}_i\}_{i=1}^{N_Q}$ and collection items $\mathcal{C} = \{\bm{x}_j\}_{j=1}^{N_C}$ as unit vectors on $\sphere$, ranking candidates by cosine similarity $\langle \bm{q}_i, \bm{x}_j \rangle$. Due to representation anisotropy~\citep{ethayarajh2019contextual,mu2018abtt,liang2022mindthegap}, both sets cluster around nonzero means $\bm{\mu}_Q$ and $\bm{\mu}_C$, with cone concentrations $r_Q = \|\bm{\mu}_Q\|_2$ and $r_C = \|\bm{\mu}_C\|_2$ in $(0, 1)$ and unit axes $\hat{\bm{\mu}}_Q = \bm{\mu}_Q / r_Q$ and $\bm{e}_1 = \bm{\mu}_C / r_C$. Every item $\bm{x}_j$ thus carries an \emph{intrinsic centrality} $\alpha_j = \langle \bm{x}_j, \bm{e}_1 \rangle$, which is larger for generic items near $\bm{e}_1$ and smaller for distinctive ones. We measure the modality gap by the axis angle $\theta = \arccos(\langle \hat{\bm{\mu}}_Q, \bm{e}_1 \rangle) \in [0^\circ, 180^\circ]$.

Measuring the gap by $\theta$ cleanly separates direction from cone concentration. Prior work~\citep{liang2022mindthegap} uses Euclidean centroid distance $\|\bm{\mu}_Q - \bm{\mu}_C\|_2$, yet $\|\bm{\mu}_Q - \bm{\mu}_C\|_2^2 = r_Q^2 + r_C^2 - 2 r_Q r_C \cos\theta$ entangles angle with $r_Q$ and $r_C$. In Table~\ref{tab:sec3_regimes}, a large centroid distance of $0.89$ on CLIP-L/14 still corresponds to an acute $79.8^\circ$, and $1.01$ on SigLIP is barely past orthogonal at $93.6^\circ$, because both mean norms $r_Q$ and $r_C$ stay well below $1$. Thus $\theta$ isolates the directional geometry governing cosine ranking, and by symmetry native text-to-image and image-to-text search on any paired corpus share the exact same angle.

\begin{table}[!t]
\centering
\caption{Query-cone geometry across encoders, showing query concentration $r_Q$, centroid distance $\|\bm{\mu}_Q - \bm{\mu}_C\|_2$, and axis angle $\theta$ to $\bm{e}_1$. Native rows average 18 text-to-image settings, generated rows average our 15 settings, composed rows average the 12 reference-edited CIRR and FashionIQ visual streams with 24 IP-CIR streams averaging $23.1^\circ$, and reference rows average the 6 compact single-domain settings.}
\label{tab:sec3_regimes}
\footnotesize
\setlength{\tabcolsep}{0pt}
\begin{tabular*}{\columnwidth}{@{\extracolsep{\fill}}lcccc@{}}
\toprule
\textbf{Query Stream} & \textbf{Conc.} & \textbf{Centroid Gap} & \textbf{Mean} $\theta$ & \textbf{Range} \\
 & $r_Q$ & $\|\bm{\mu}_Q - \bm{\mu}_C\|_2$ & deg & deg \\
\midrule
\multicolumn{5}{@{}l}{\emph{Native Text-to-Image Queries, $\theta$ and Gap Symmetric for I2T}} \\
BLIP & 0.69 & 0.69 & $62.9^\circ$ & $60^\circ$ to $64^\circ$ \\
CLIP-L/14 & 0.66 & 0.89 & $79.8^\circ$ & $74^\circ$ to $82^\circ$ \\
SigLIP & 0.70 & 1.01 & $93.6^\circ$ & $87^\circ$ to $98^\circ$ \\
\midrule
\multicolumn{5}{@{}l}{\emph{Shared-Encoder Visual Query Streams}} \\
Generated Images & 0.74 & 0.27 & $21.1^\circ$ & $14^\circ$ to $34^\circ$ \\
Composed Images & 0.76 & 0.29 & $21.4^\circ$ & $12^\circ$ to $29^\circ$ \\
Reference Images & 0.71 & 0.01 & \phantom{0}$0.7^\circ$ & $0.0^\circ$ to $1.6^\circ$ \\
\bottomrule
\end{tabular*}
\end{table}

\begin{figure*}[!t]
    \centering
    \includegraphics[width=\textwidth]{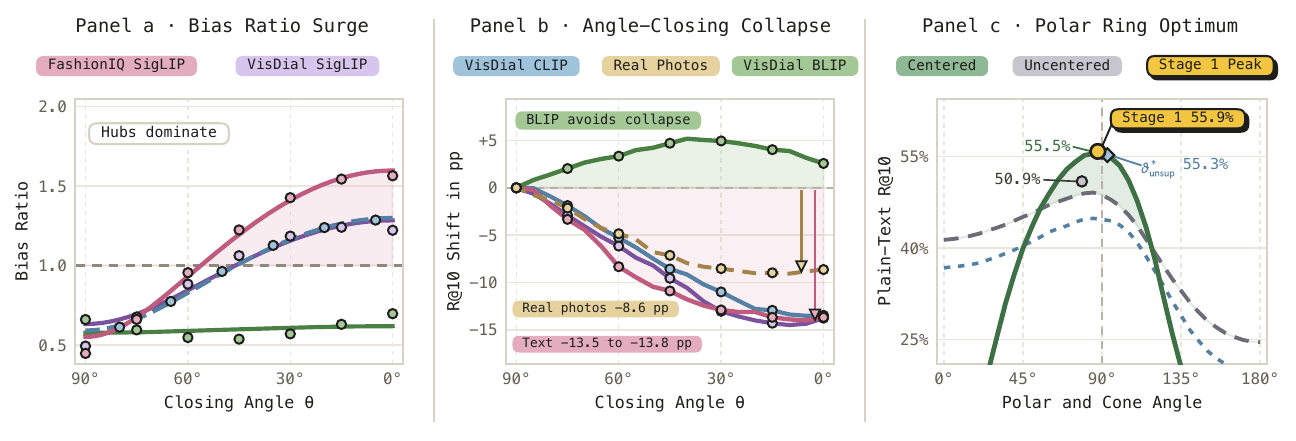}
    \caption{Angular dynamics across cross-modal retrieval. Closing $\theta$ from $90^\circ$ to $0^\circ$ pushes $D_{\mathrm{bias}}(\theta)$ past $1$ in Panel~a and lowers CLIP-L/14, SigLIP, and real-photo R@10 while BLIP avoids collapse in Panel~b. Across our 15 settings in Panel~c, centering queries at $90^\circ$ removes sideways bias $b_\perp$, while $\vartheta^*_{\mathrm{unsup}}$ tracks the Stage~1 peak from Section~\ref{sec:method}.}
    \label{fig:sec3_curves}
\end{figure*}

Table~\ref{tab:sec3_regimes} contrasts three angular regimes. Native queries remain at wide angles from $60^\circ$ to $98^\circ$ across individual settings. Explicit gap-closing alignment~\citep{zhang2024connect,fahim2024modality,schrodi2025two} pulls $\theta$ toward $0^\circ$ directly. Composed and generative retrieval collapse $\theta$ even with frozen encoders because generated and reference images pass through the same vision encoder as $\mathcal{C}$, landing inside the collection cone at $14^\circ$ to $34^\circ$ across our 15 settings, down to $12^\circ$ on open-domain composed search~\citep{liu2021cirr}, and at just $0.7^\circ$ for standalone real reference images. We next examine why these narrow angles trigger hubs.

\subsection{Cosine Decomposition and \texorpdfstring{$\cos^2\theta$}{cos2(theta)} Scaling}
\label{subsec:cos2law}

Writing each query as $\bm{q}_i = r_Q \hat{\bm{\mu}}_Q + \bm{r}_i$ with centered residual $\bm{r}_i = \bm{q}_i - \bm{\mu}_Q$ and expanding $\hat{\bm{\mu}}_Q = \cos\theta\,\bm{e}_1 + \sin\theta\,\bm{e}_2$ for a unit vector $\bm{e}_2$ orthogonal to $\bm{e}_1$ splits every cosine score into three exact terms,
\begin{equation}
\langle \bm{q}_i, \bm{x}_j \rangle =
\underbrace{\langle \bm{r}_i, \bm{x}_j \rangle}_{S_{\mathrm{sem}}} +
\underbrace{r_Q \cos\theta \cdot \alpha_j}_{b_\parallel} +
\underbrace{r_Q \sin\theta \cdot \langle \bm{x}_j, \bm{e}_2 \rangle}_{b_\perp}.
\label{eq:cos_decomp}
\end{equation}
Here $S_{\mathrm{sem}}$ captures query-specific semantics, whereas $b_\parallel + b_\perp$ is query-independent and awards item $j$ the exact same offset on every search. Under cone anisotropy, items vary far more widely along $\bm{e}_1$ than along $\bm{e}_2$, so the across-item variance of this query-independent offset scales primarily with $r_Q^2 \Var(\alpha_j) \cos^2\theta$. Shrinking $\theta$ toward $0^\circ$ inflates $b_\parallel$, whereas near $90^\circ$ the $\cos\theta$ term vanishes and only the smaller sideways offset $b_\perp$ remains. Comparing the across-item spread of this offset against the median semantic spread yields the bias ratio
\begin{equation}
D_{\mathrm{bias}}(\theta) = \frac{\Std_j(b_\parallel + b_\perp)}{\med_i\,\Std_j(S_{\mathrm{sem}})}.
\label{eq:dbias}
\end{equation}
When $D_{\mathrm{bias}}(\theta) < 1$, query semantics govern the ranking. Once a smaller angle pushes $D_{\mathrm{bias}}(\theta)$ above $1$, the query-independent offset dominates and turns generic items near $\bm{e}_1$ into hubs.

\begin{table}[!t]
\centering
\caption{Angle closing and generated visual queries across our 15 settings. $D_{\mathrm{bias}} > 1$ indicates that query-independent offset exceeds query semantics, and Top-1\% is the share of top-10 slots taken by the most frequently retrieved 1\% of items.}
\label{tab:sec3_hub_sweep}
\footnotesize
\setlength{\tabcolsep}{0pt}
\begin{tabular*}{\columnwidth}{@{\extracolsep{\fill}}lccc@{}}
\toprule
\textbf{Setting} & \textbf{R@10} $\uparrow$ & \textbf{Bias} $\downarrow$ & \textbf{Top-1\%} $\downarrow$ \\
 & \% & $D_{\mathrm{bias}}$ & Share \% \\
\midrule
\multicolumn{4}{@{}l}{\emph{Text Queries, Rigid Rotation}} \\
Native Text, $78.5^\circ$ & 50.94 & 0.54 & 16.85 \\
Rotated to $60^\circ$ & 47.12 & 0.79 & 18.37 \\
Rotated to $30^\circ$ & 43.35 & 1.08 & 20.03 \\
Closed to $0^\circ$ & 41.36 & 1.22 & 21.41 \\
BLIP at $0^\circ$ & 43.08 & 0.79 & 18.07 \\
\midrule
\multicolumn{4}{@{}l}{\emph{Generated Visual Queries}} \\
BLIP & 49.44 & 0.58 & 12.04 \\
CLIP-L/14 and SigLIP & 25.36 & 1.37 & 30.70 \\
15-Setting Mean & 33.39 & 1.10 & 24.48 \\
\bottomrule
\end{tabular*}
\end{table}

Alongside Recall@10, denoted R@10, we measure hubness~\citep{radovanovic2010hubs} by Top-1\% share, the percentage of top-10 slots taken by the most frequently retrieved 1\% of items. Rotating all queries rigidly in the plane of $\bm{e}_1$ and $\bm{e}_2$ moves their mean to any $\theta \in [0^\circ, 90^\circ]$ while preserving every unit norm and pairwise query similarity. In Table~\ref{tab:sec3_hub_sweep} and Figures~\ref{fig:sec3_curves}a and~\ref{fig:sec3_curves}b, all 10 CLIP-L/14 and SigLIP settings cross $D_{\mathrm{bias}} = 1$ between $41^\circ$ and $58^\circ$. Closing $\theta$ to $0^\circ$ across all 15 settings drops mean R@10 from $50.94\%$ to $41.36\%$, raises Top-1\% share from $16.85\%$ to $21.41\%$, and multiplies never-retrieved images on VisDial-2K with SigLIP over sixteenfold from $0.87\%$ to $14.58\%$. Image-to-text search across the three paired corpora drops symmetrically from $77.29\%$ to $62.30\%$, losing over $21$ points on MSCOCO-5K for both CLIP-L/14 and SigLIP.

Encoder contrast and real-photo controls further confirm this mechanism. On the less concentrated BLIP space, $D_{\mathrm{bias}}$ stays at $0.79$ even at $0^\circ$ with no hub spike, avoiding collapse on VisDial-2K in Figure~\ref{fig:sec3_curves}b and limiting its mean drop across five benchmarks to $1.86$ points from $44.94\%$ to $43.08\%$, versus $13.44$ points on CLIP-L/14 and SigLIP. The same $D_{\mathrm{bias}} = 1$ threshold explains why generated visual queries fail in Table~\ref{tab:sec3_hub_sweep}. Because they share the vision encoder, they land at narrow angles where BLIP stays below $1$ and rises to $49.44\%$, whereas CLIP-L/14 and SigLIP reach $D_{\mathrm{bias}} = 1.37$, fall to $25.36\%$ R@10, and cede $30.70\%$ of all top-10 slots to 1\% of images. To rule out synthesis artifacts, we also form real-photo proxy queries with zero synthetic pixels and no self-matching by combining $\bm{\mu}_C$ with each target photo's orthogonal component perturbed by the difference of two random real photos. Rotating these real-photo queries from $90^\circ$ to $0^\circ$ still drops SigLIP R@10 from $79.51\%$ to $70.88\%$ on VisDial-2K and from $57.56\%$ to $47.11\%$ on FashionIQ-Dial.

\subsection{Why a Fixed \texorpdfstring{$90^\circ$}{90-Degree} Angle Is Suboptimal}
\label{subsec:optangle}

Because $\cos\theta$ vanishes at $90^\circ$, placing queries at a right angle removes axial bias $b_\parallel$. Rotating uncentered queries to $90^\circ$, however, sets $\sin 90^\circ = 1$ and maximizes sideways bias $b_\perp$, lowering R@10 from $50.94\%$ to $48.71\%$ and pushing Top-1\% share to $20.74\%$ in Table~\ref{tab:sec3_polar}. Removing both biases requires centering first. Estimating $\bm{\mu}_Q$ and the median residual norm $\med_k \|\bm{r}_k\|_2$ on unlabeled calibration queries $\Qcal$, we form scaled residuals $\tilde{\bm{r}}_i = \bm{r}_i / \med_k \|\bm{r}_k\|_2$ and steer queries to polar angle $\vartheta \in (0^\circ, 180^\circ)$ via
\begin{equation}
\bm{q}_i(\vartheta) = \normop\!\big(\sin\vartheta\,\tilde{\bm{r}}_i + \cos\vartheta\,\bm{e}_1\big).
\label{eq:polar_steer}
\end{equation}
Centering distributes queries in a ring around $\bm{e}_1$ near polar angle $\vartheta$ and removes both mean offsets before normalization. At $90^\circ$, $D_{\mathrm{bias}}$ drops to $0.20$, Top-1\% share falls to $10.30\%$, text R@10 rises to $55.54\%$, and generated visual queries climb from $33.39\%$ to $44.46\%$. Tilting the same centered queries down to $30^\circ$ and $10^\circ$ exposes pure axial collapse, where $10^\circ$ drops R@10 to $3.34\%$ and concentrates $91.14\%$ of top-10 slots in the top 1\% of items.

\begin{table}[!t]
\centering
\caption{Right-angle and polar angle sweeps across the same 15 settings as Table~\ref{tab:sec3_hub_sweep}. Centering at $90^\circ$ clears mean bias, $\vartheta^*_{\mathrm{unsup}}$ balances upper-tail scores with zero labels, and Stage~1 optimal steering from Section~\ref{subsec:stage1} reaches peak single-stage text accuracy.}
\label{tab:sec3_polar}
\footnotesize
\setlength{\tabcolsep}{0pt}
\begin{tabular*}{\columnwidth}{@{\extracolsep{\fill}}lccc@{}}
\toprule
\textbf{Setting} & \textbf{R@10} $\uparrow$ & \textbf{Bias} $\downarrow$ & \textbf{Top-1\%} $\downarrow$ \\
 & \% & $D_{\mathrm{bias}}$ & Share \% \\
\midrule
\multicolumn{4}{@{}l}{\emph{Text Queries}} \\
Uncentered, $90^\circ$ & 48.71 & 0.57 & 20.74 \\
Centered, $90^\circ$ & 55.54 & \best{0.20} & 10.30 \\
Centered, $30^\circ$ & 25.32 & 2.07 & 37.95 \\
Centered, $10^\circ$ & \phantom{0}3.34 & 6.68 & 91.14 \\
Centered, $\vartheta^*_{\mathrm{unsup}}$ & 55.25 & 0.21 & 10.71 \\
Stage~1 Optimal, $\omega$ and $\vartheta^*$ & \best{55.86} & 0.27 & \best{10.10} \\
\midrule
\multicolumn{4}{@{}l}{\emph{Generated Visual Queries}} \\
Centered, $90^\circ$ & \best{44.46} & \best{0.12} & 12.55 \\
Stage~1 Optimal, $\omega$ and $\vartheta^*$ & 44.27 & 0.20 & \best{12.37} \\
\bottomrule
\end{tabular*}
\end{table}

Even after centering, $90^\circ$ is rarely optimal because top-$K$ retrieval is governed by extreme upper-tail scores rather than averages. Every unit item has equatorial projection length $\sqrt{1 - \alpha_j^2}$ orthogonal to $\bm{e}_1$. On compact collections, central items have shorter projections there and under-compete, favoring an acute angle below $90^\circ$. On large open-domain collections or strongly anisotropic encoders such as SigLIP, generic items also align with dominant equatorial axes and keep winning top ranks, favoring an obtuse angle above $90^\circ$ whose negative $\cos\vartheta$ suppresses these residual hubs in Figure~\ref{fig:sec3_curves}c.

We can estimate this angle in closed form without labels. Dropping the positive query-only norm and dividing by $\sin\vartheta > 0$ leaves per-query rankings unchanged, so Equation~\eqref{eq:polar_steer} scores items equivalently by $\langle \tilde{\bm{r}}_i, \bm{x}_j \rangle + \kappa \alpha_j$ with $\kappa = \cot\vartheta$. Let $h_j = \tau^{-1}\ln\!\big(|\Qcal|^{-1}\sum_i e^{\tau\langle\tilde{\bm{r}}_i, \bm{x}_j\rangle}\big)$ denote item $j$'s smooth peak score at $90^\circ$ over $\Qcal$, where $\tau = \sqrt{\ln|\Qcal|}/\sigma$ and $\sigma$ is the median score spread at $90^\circ$. Steering shifts this peak score to $h_j + \kappa \alpha_j$. Minimizing its across-item variance equalizes upper-tail competition and yields
\begin{equation}
\kappa^* = -\frac{\Cov(h_j, \alpha_j)}{\Var(\alpha_j)}, \qquad \vartheta^*_{\mathrm{unsup}} = \operatorname{atan2}(1, \kappa^*).
\label{eq:opt_angle_unsup}
\end{equation}
Because acute and obtuse optima across individual settings span $75^\circ$ to $101^\circ$ and average near $90^\circ$ over all 15 settings in Table~\ref{tab:sec3_polar} and Figure~\ref{fig:sec3_curves}c, label-free $\vartheta^*_{\mathrm{unsup}}$ reaches $55.25\%$ and Stage~1 optimal steering reaches $55.86\%$, showing that native queries rarely sit at their optimal angle.

\subsection{Beyond Angle to Query Covariance}
\label{subsec:secondary}

Calibrating the polar angle resolves axial bias, yet a second distortion persists in the residual query covariance $\bm{\Sigma}_Q$. Even at zero mean bias, item $j$ has score variance $\Var_i\langle \bm{r}_i, \bm{x}_j \rangle = \bm{x}_j^\top \bm{\Sigma}_Q \bm{x}_j$. When $\bm{\Sigma}_Q$ stretches sharply along a few axes, aligned items experience wider score fluctuations across queries and enter the extreme top-$K$ ranks more often, even in native search.

This distortion intensifies for diffusion-generated visual queries. Their covariance $\bm{\Sigma}_D$ collapses onto shared lighting and background axes, lowering effective rank $\reff(\bm{\Sigma}_D) = (\tr \bm{\Sigma}_D)^2 / \|\bm{\Sigma}_D\|_F^2$ below that of text covariance $\bm{\Sigma}_T$ on CLIP-L/14 and SigLIP and weakening fine-grained cues. Alignment with top collection axes also expands visual score spread across items to $1.34\times$ that of text, letting visual scores drown out text when fused by simple addition. Because angle steering alone leaves covariance shape unchanged, centered $90^\circ$ and Stage~1 steering on generated queries in Table~\ref{tab:sec3_polar} plateau at $44.46\%$ and $44.27\%$ against $50.94\%$ for native text, motivating the joint angle and covariance calibration in Section~\ref{sec:method}.
\section{Single-Vector Cone Calibration}
\label{sec:method}

\begin{figure}[!t]
\centering
\includegraphics[width=\columnwidth]{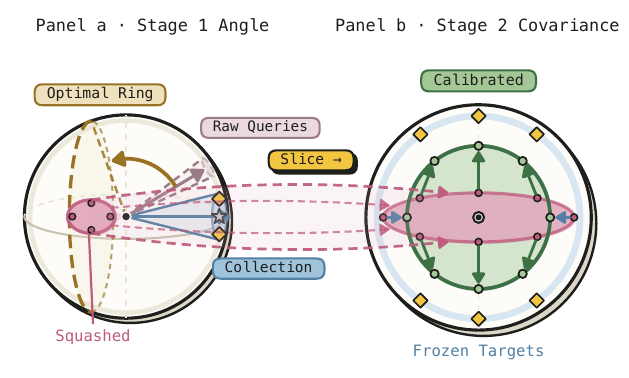}
\caption{Two-stage calibration in \method{}. Stage~1 centers and steers queries $\Qset$ around $\bm{e}_1$ toward polar angle $\vartheta^*$ in Panel~a. Stage~2 applies rotation-free transport $\bm{T}_\beta$ to move $\hat{\bm{\Sigma}}_Q$ toward $\hat{\bm{\Sigma}}_{\mathrm{ref}}$, sketched in $\bm{e}_1^\perp$ in Panel~b, with both stages folding into one unit query vector.}
\label{fig:monge_geometry}
\end{figure}

Over a frozen collection $\mathcal{C} \subset \sphere$, any affine single-vector calibration before normalization controls two geometric properties, cone angle and residual spread. Matching Section~\ref{sec:mechanism}, \method{} calibrates cone angle in Stage~1 and residual covariance in Stage~2, as illustrated in Figure~\ref{fig:monge_geometry}. Both stages are training-free and estimate all distribution statistics from unlabeled $\mathcal{C}$ and $\Qcal$.

\subsection{Stage 1 Cone Angle Calibration}
\label{subsec:stage1}

On a single-domain collection, subtracting the full query mean $\bm{\mu}_Q$ removes sideways bias cleanly. When queries target a specific sub-domain of a broader multi-domain collection, however, $\bm{\mu}_Q$ also carries useful sub-domain localization. Retaining a fraction $\omega \in [0, 1]$ of $\bm{\mu}_Q$ generalizes the centered residual of Section~\ref{sec:mechanism} to preserve this coarse localization while stripping global hub drift. Rescaling by the single median norm on $\Qcal$ aligns overall scale while keeping the map affine and preserving per-query norm variation, and steering toward polar angle $\vartheta^* \in (0^\circ, 180^\circ)$ gives
\begin{equation}
\bm{r}_i = \bm{q}_i - (1 - \omega)\bm{\mu}_Q,\;\; \bm{q}_i^{(\mathrm{S1})} = \normop\!\big(\sin\vartheta^*\tilde{\bm{r}}_i + \cos\vartheta^*\bm{e}_1\big),
\label{eq:stage1}
\end{equation}
where $\tilde{\bm{r}}_i = \bm{r}_i / \med_k \|\bm{r}_k\|_2$. Setting $\omega = 0$ and $\vartheta^* = \vartheta^*_{\mathrm{unsup}}$ from Equation~\eqref{eq:opt_angle_unsup} directly recovers the label-free formulation in Equation~\eqref{eq:polar_steer}.

\subsection{Stage 2 Rotation-Free Covariance Transport}
\label{subsec:stage2}

Stage~2 reshapes the centered query covariance $\hat{\bm{\Sigma}}_Q$ toward a reference covariance $\hat{\bm{\Sigma}}_{\mathrm{ref}}$ on $\Qcal$, estimating both via parameter-free Oracle Approximating Shrinkage~\citep{chen2010oas} so matrix inversion stays well-conditioned. For native text or image queries, we set $\hat{\bm{\Sigma}}_{\mathrm{ref}} = (\tr(\hat{\bm{\Sigma}}_Q)/d)\bm{I}_d$ to gently damp spiky axes toward isotropy. For synthesized or composed visual queries, we set $\hat{\bm{\Sigma}}_{\mathrm{ref}} = \hat{\bm{\Sigma}}_T$ from unpaired calibration text, restoring collapsed variance along user-intent axes without amplifying noise via raw whitening or background clutter via collection covariance $\hat{\bm{\Sigma}}_C$.

Because $\mathcal{C}$ is frozen, reshaping $\hat{\bm{\Sigma}}_Q$ must avoid spurious rotations that twist queries away from true matches. Minimizing expected squared displacement $\min_{\bm{T}} \mathbb{E}\|\bm{r} - \bm{T}\bm{r}\|_2^2$ subject to $\bm{T}\hat{\bm{\Sigma}}_Q\bm{T}^\top = \hat{\bm{\Sigma}}_{\mathrm{ref}}$ yields the unique rotation-free Bures-Wasserstein Monge map~\citep{bhatia2019bures,peyre2019computational} and its displacement interpolation,
\begin{equation}
\begin{aligned}
\Tmonge &= \hat{\bm{\Sigma}}_Q^{-1/2}\big(\hat{\bm{\Sigma}}_Q^{1/2}\hat{\bm{\Sigma}}_{\mathrm{ref}}\hat{\bm{\Sigma}}_Q^{1/2}\big)^{1/2}\hat{\bm{\Sigma}}_Q^{-1/2}, \\
\bm{T}_\beta &= (1 - \beta)\bm{I}_d + \beta\Tmonge,
\end{aligned}
\label{eq:monge_map}
\end{equation}
for $\beta \in [0, 1]$. The map $\bm{T}_\beta$ acts in $\mathbb{R}^d$ and is sketched in $\bm{e}_1^\perp$ in Figure~\ref{fig:monge_geometry}b. When $\hat{\bm{\Sigma}}_{\mathrm{ref}}$ is spherical, $\Tmonge$ reduces to scaled ZCA whitening, unifying native damping and cross-stream transport under one operator. To preserve the target polar angle, we apply $\bm{T}_\beta$ to $\bm{r}_i$ prior to median rescaling and angle steering in Equation~\eqref{eq:stage1}, outputting one unit vector $\hat{\bm{q}}_i$. On generated queries, transport reduces visual-to-text score spread from $1.34\times$ to $1.16\times$, allowing two-stream pipelines to merge calibrated text and visual vectors directly as $\normop(\hat{\bm{q}}_{T,i} + \lambda\,\hat{\bm{q}}_{D,i})$. Composed pipelines such as IP-CIR~\citep{li2025ipcir} form text and composed visual streams from the reference image, edit text, and synthesized target, applying the same calibration and unit merge.

Our closed-form formulation \method{}-0 requires no validation labels, setting $\omega = 0$, $\vartheta^* = \vartheta^*_{\mathrm{unsup}}$ on the transported residuals, $\lambda = 1$, and $\beta = 0.25$ for native search or $\beta = \min(1, \reff(\hat{\bm{\Sigma}}_T)/\reff(\hat{\bm{\Sigma}}_D))$ for visual queries so transport saturates when visual rank collapses below text. On large multi-domain collections where targets occupy a narrow sub-domain, however, unlabeled queries alone cannot separate helpful domain localization in $\bm{\mu}_Q$ from global bias. Given a validation set $\Qval$, \method{} keeps all means and covariances estimated strictly on unlabeled $\mathcal{C}$ and $\Qcal$, selecting only the bounded scalars $\omega, \beta \in [0, 1]$ at quarter steps with native $\beta \in \{0, 0.25\}$, polar angle $\vartheta^* \in [25^\circ, 135^\circ]$ alongside $\vartheta^*_{\mathrm{unsup}}$, and stream weight $\lambda$ near $1$.

\subsection{Single-Vector Folding and Index Compatibility}
\label{subsec:folding}

Because every step prior to normalization is affine in $\bm{q}_i$, Stage~1 and Stage~2 collapse offline into a single map $\hat{\bm{q}}_i = \normop(\bm{A}\bm{q}_i + \bm{b})$, where $\bm{A} = (\sin\vartheta^* / m)\bm{T}_\beta$, $\bm{b} = \cos\vartheta^*\,\bm{e}_1 - (1 - \omega)\bm{A}\bm{\mu}_Q$, and $m = \med_k \|\bm{T}_\beta \bm{r}_k\|_2$. Offline fitting computes only lightweight sample statistics on $\Qcal$ and $\mathcal{C}$ and $O(d^3)$ symmetric eigendecompositions, leaving every collection vector untouched. Online, \method{} performs a single $O(d^2)$ matrix-vector product per query, stores no per-item score tables, and searches any existing HNSW, IVF, or exact inner-product index directly without rebuilding or reranking.
\section{Quantitative Evaluation}
\label{sec:exp}

We evaluate \method{}-0 and \method{} across five public datasets, three frozen dual encoders, and three retrieval paradigms, using BLIP~\citep{li2022blip}, CLIP-L/14~\citep{radford2021clip}, and SigLIP-SO400M~\citep{zhai2023siglip}.

\textbf{Benchmarks and Protocol.}
For native cross-modal search without generated images, we evaluate bidirectional retrieval on the official MSCOCO-5K Karpathy split~\citep{lin2014mscoco}, VisDial-2K~\citep{das2017visdial}, and FashionIQ-Dial~\citep{wu2021fashioniq}, together with text-to-image search on the $50{,}000$-image VisDial-50K pool averaged across FLAN, Human, and ChatGPT dialogue agents. For generative retrieval, we test single-turn standalone VisRet~\citep{wu2025visret} and fused Diffusion-Bridge~\citep{khan2025dbridge} on VisDial-2K turn-0 captions, multi-turn DAR~\citep{long2025dar} across the five dialogue benchmarks forming our 15 settings alongside its standalone generated-image stream, and multi-generator search pairing SDXL-Turbo~\citep{sauer2024add}, SD-2.1~\citep{rombach2022ldm}, and PixArt-XL~\citep{chen2024pixart} across fine-grained CUB-200~\citep{wah2011cub} and open-domain CIRR-4181~\citep{liu2021cirr}. For composed image retrieval with IP-CIR~\citep{li2025ipcir}, we pair SDXL-Turbo and InstructPix2Pix~\citep{brooks2023instructpix2pix} on official validation queries of CIRR-4181 and the three garment subsets of FashionIQ-15.4K, reporting their three-category average and excluding each query's reference image as standard. Across all benchmarks, disjoint unlabeled $\Qcal$ and validation $\Qval$ are drawn strictly from official training splits, and we evaluate on all official test or validation queries against the full unmodified collections. Together these span 90 encoder-corpus-generator settings, comprising 18 native text-to-image, 9 native image-to-text, 6 single-turn generative, 15 DAR, 18 multi-generator, and 24 IP-CIR settings.

\begin{table*}[!t]
\centering
\caption{Single-vector, index-preserving native bidirectional retrieval in percent without per-item score tables or generated images on full official evaluation splits. \method{}-0 uses zero validation labels, while \method{}, denoted Ours, selects the scalars of Section~\ref{subsec:stage2} on $\Qval$. Bold marks the best R@10 in each row and every metric improved over Raw.}
\label{tab:native_bimodal}
\small
\setlength{\tabcolsep}{8.0pt}
\begin{tabular}{@{}lccccccc@{}}
\toprule
\textbf{Native Cross-Modal Setting} & \multicolumn{4}{c}{\textbf{R@10} $\uparrow$} & \textbf{R@1} $\uparrow$ & \textbf{Top-1\%} $\downarrow$ & \textbf{ZE} $\downarrow$ \\
\cmidrule(lr){2-5}
 & Raw & Ctr.\ $90^\circ$ & \method{}-0 & \textbf{\method{}} & Raw $\to$ Ours & Raw $\to$ Ours & Raw $\to$ Ours \\
\midrule
\multicolumn{8}{@{}l}{\emph{Text-to-Image Retrieval across Three Encoders}} \\
MSCOCO-5K, 5K Images & 81.42 & 81.62 & 81.71 & \best{82.48} & 49.19 $\to$ \best{50.61} & \phantom{0}4.77 $\to$ \phantom{0}\best{3.52} & \phantom{0}0.34 $\to$ \phantom{0}\best{0.10} \\
VisDial-2K, 2K Images & 81.14 & \best{84.59} & 83.98 & 84.41 & 48.34 $\to$ \best{51.94} & \phantom{0}8.58 $\to$ \phantom{0}\best{4.38} & \phantom{0}4.36 $\to$ \phantom{0}\best{1.21} \\
FashionIQ-Dial, 3.6K Images & 33.08 & 38.93 & \best{39.44} & 38.89 & 12.93 $\to$ \best{15.18} & 14.07 $\to$ \phantom{0}\best{6.38} & 46.27 $\to$ \best{25.78} \\
\quad Paired 3-Corpus Mean & 65.21 & 68.38 & 68.38 & \best{68.59} & 36.82 $\to$ \best{39.24} & \phantom{0}9.14 $\to$ \phantom{0}\best{4.76} & 16.99 $\to$ \phantom{0}\best{9.03} \\
VisDial-50K, 3-Agent Mean & 46.83 & 51.39 & 51.86 & \best{52.51} & 21.38 $\to$ \best{25.56} & 20.53 $\to$ \best{12.16} & 77.19 $\to$ \best{72.13} \\
\midrule
\multicolumn{8}{@{}l}{\emph{Text-to-Image Breakdown by Encoder, 18 Settings}} \\
BLIP & 52.27 & 57.31 & \best{58.18} & 58.16 & 24.42 $\to$ \best{28.80} & 15.87 $\to$ \phantom{0}\best{9.08} & 47.52 $\to$ \best{40.62} \\
CLIP-L/14 & 50.83 & 55.81 & 55.73 & \best{55.98} & 24.33 $\to$ \best{28.57} & 18.71 $\to$ \phantom{0}\best{9.00} & 49.75 $\to$ \best{41.36} \\
SigLIP & 64.96 & 66.53 & 66.46 & \best{67.52} & 38.55 $\to$ \best{39.83} & \phantom{0}9.92 $\to$ \phantom{0}\best{7.30} & 44.00 $\to$ \best{39.76} \\
\rowcolor{oursbg}
\textbf{Overall T2I Mean, 18 Settings} & 56.02 & 59.88 & 60.12 & \best{60.55} & 29.10 $\to$ \best{32.40} & 14.83 $\to$ \phantom{0}\best{8.46} & 47.09 $\to$ \best{40.58} \\
\midrule
\multicolumn{8}{@{}l}{\emph{Image-to-Text Retrieval, Symmetric Paired Corpora}} \\
MSCOCO-5K, 25K Captions & 92.42 & 91.49 & 92.25 & \best{93.35} & 67.48 $\to$ \best{70.29} & \phantom{0}7.00 $\to$ \phantom{0}\best{5.33} & 19.13 $\to$ \best{17.12} \\
VisDial-2K, 2K Dialogues & 82.43 & 83.62 & 85.40 & \best{86.26} & 49.13 $\to$ \best{55.25} & \phantom{0}6.21 $\to$ \phantom{0}\best{3.89} & \phantom{0}5.43 $\to$ \phantom{0}\best{1.69} \\
FashionIQ-Dial, 900 Dialogues & 57.03 & 55.44 & 60.45 & \best{60.67} & 25.15 $\to$ \best{28.22} & \phantom{0}7.55 $\to$ \phantom{0}\best{4.72} & \phantom{0}7.26 $\to$ \phantom{0}\best{3.52} \\
\rowcolor{oursbg}
\textbf{Paired I2T Mean, 9 Settings} & 77.29 & 76.85 & 79.37 & \best{80.09} & 47.25 $\to$ \best{51.25} & \phantom{0}6.92 $\to$ \phantom{0}\best{4.65} & 10.61 $\to$ \phantom{0}\best{7.44} \\
\bottomrule
\end{tabular}
\end{table*}

\begin{table*}[!t]
\centering
\caption{Mean R@10 in percent across generative and composed retrieval on full official evaluation splits, averaged over BLIP, CLIP-L/14, and SigLIP. Bold marks the best score, underline marks the strongest baseline, green numbers show gains over Raw Host, No-Gen denotes plain text or the non-generative IP-CIR branch, and indented rows are subsets of the 15-setting DAR mean.}
\label{tab:main_baselines}
\small
\setlength{\tabcolsep}{4.0pt}
\resizebox{\textwidth}{!}{%
\begin{tabular}{@{}lccccccccc@{}}
\toprule
\textbf{Task Family and Benchmark} & \textbf{No-Gen} & \textbf{Raw Host} & \textbf{ABTT} & \textbf{QB-Norm} & \textbf{DBNorm} & \textbf{CSLS} & \textbf{NNN} & \textbf{\method{}-0} & \textbf{\method{}} \\
\midrule
\multicolumn{10}{@{}l}{\emph{Single-Turn Generative Retrieval, VisDial-2K Turn 0}} \\
VisRet Standalone & 92.08 & 65.36 & 79.59 & 82.56 & 78.83 & 79.02 & \second{83.16} & \best{87.55} & 87.42~\gain{22.06} \\
Diffusion-Bridge Fused & 92.08 & 83.88 & 89.55 & 91.84 & 91.04 & 91.05 & \second{91.88} & 92.82 & \best{93.38}~\gain{9.50} \\
\midrule
\multicolumn{10}{@{}l}{\emph{Multi-Turn Dialogue Generative Retrieval, DAR}} \\
\rowcolor{oursbg}
\textbf{15-Setting Mean} & 50.94 & 47.04 & 53.53 & 56.84 & 55.82 & 56.13 & \second{58.42} & 59.36 & \best{60.72}~\gain{13.68} \\
\quad VisDial-2K & 81.14 & 82.22 & 87.45 & 89.39 & 88.68 & 88.63 & \second{89.50} & \best{90.92} & 90.26~\gain{8.04} \\
\quad FashionIQ-Dial & 33.08 & 26.00 & 30.89 & 35.33 & 32.89 & 33.67 & \second{36.07} & 38.07 & \best{39.22}~\gain{13.22} \\
\quad VisDial-50K, 3-Agent Mean & 46.83 & 42.33 & 49.77 & 53.17 & 52.51 & 52.79 & \second{55.51} & 55.94 & \best{58.04}~\gain{15.71} \\
Standalone DAR Stream, 15-Setting & 50.94 & 33.39 & 43.55 & 45.14 & 43.35 & 43.67 & \second{47.08} & 51.69 & \best{51.83}~\gain{18.44} \\
\midrule
\multicolumn{10}{@{}l}{\emph{Multi-Generator Text-to-Image Retrieval, Three Diffusion Architectures}} \\
CUB-200, SDXL-Turbo / SD-2.1 / PixArt-XL & \phantom{0}6.43 & \phantom{0}4.14 & \phantom{0}6.74 & \second{\phantom{0}8.04} & \phantom{0}6.07 & \phantom{0}5.77 & \phantom{0}7.98 & \phantom{0}8.58 & \best{10.62}~\gain{6.48} \\
CIRR-4181, SDXL-Turbo / SD-2.1 / PixArt-XL & 53.32 & 44.53 & 52.25 & \second{52.81} & 51.57 & 50.67 & 50.28 & 55.38 & \best{58.93}~\gain{14.40} \\
\midrule
\multicolumn{10}{@{}l}{\emph{Composed Image Retrieval, IP-CIR}} \\
\rowcolor{oursbg}
CIRR-4181, SDXL-Turbo & 61.80 & 63.29 & 67.31 & 67.04 & \second{68.33} & 67.54 & 65.24 & 69.86 & \best{70.40}~\gain{7.11} \\
\rowcolor{oursbg}
CIRR-4181, InstructPix2Pix & 61.80 & 64.12 & 69.52 & 69.13 & \second{70.41} & 69.78 & 67.25 & 72.30 & \best{72.84}~\gain{8.72} \\
\rowcolor{oursbg}
FashionIQ-15.4K, SDXL-Turbo & 20.57 & 22.41 & 29.90 & 31.68 & 31.89 & 31.82 & \second{32.80} & 33.62 & \best{34.61}~\gain{12.20} \\
\rowcolor{oursbg}
FashionIQ-15.4K, InstructPix2Pix & 20.57 & 22.84 & 32.26 & 33.94 & 34.38 & 34.24 & \second{35.03} & 36.31 & \best{36.63}~\gain{13.79} \\
\bottomrule
\end{tabular}%
}
\end{table*}

\textbf{Baselines and Metrics.}
Using the exact same unlabeled $\Qcal$ and $\mathcal{C}$, we compare against five hubness-mitigation baselines, ABTT~\citep{mu2018abtt}, QB-Norm~\citep{bogolin2022qbnorm}, DBNorm~\citep{wang2023dbnorm}, CSLS~\citep{conneau2018csls}, and NNN~\citep{chowdhury2024nnn}. Each baseline follows its standard configuration, with ABTT and DBNorm tuning their single scalar on $\Qval$ and NNN tuning its weight on $\Qval$ for standalone DAR visual queries. Under the same protocol, \method{} selects the low-dimensional scalars of Section~\ref{subsec:stage2} on $\Qval$, whereas \method{}-0 uses zero validation labels. We report R@10, R@1, Top-1\% hub share, and zero-exposure rate ZE, the percentage of collection items never retrieved in any top-10 list.

\subsection{Native Bidirectional Cross-Modal Retrieval}
\label{subsec:rq1}

Table~\ref{tab:native_bimodal} reports plain text-to-image and image-to-text search without generated images. Even native queries from pretrained encoders exhibit heavy hub concentration, with the top 1\% of images claiming $20.53\%$ of all top-10 slots on VisDial-50K. Fixing a centered $90^\circ$ angle helps BLIP and CLIP-L/14, yet lowers accuracy on both MSCOCO-5K and FashionIQ-Dial image-to-text search, confirming the suboptimality of a fixed $90^\circ$ angle from Sections~\ref{subsec:optangle} and~\ref{subsec:stage1}.

Without any validation labels, \method{}-0 improves over raw search on six of seven corpus rows and every encoder mean, lifting FashionIQ-Dial image-to-text from $57.03\%$ to $60.45\%$ and dipping by only $0.17$ points on MSCOCO-5K image-to-text. On FashionIQ-Dial text-to-image and on BLIP overall, \method{}-0 already edges past \method{}. By retaining a partial query mean via validation-selected scalars, full \method{} raises both R@10 and R@1 on every benchmark while cutting Top-1\% share and ZE across every row in Table~\ref{tab:native_bimodal}. Overall, \method{} lifts SigLIP text-to-image to $67.52\%$ and boosts mean R@10 by $4.53$ points on text-to-image and $2.80$ points on image-to-text, including gains of $5.68$ points on VisDial-50K and $0.93$ points on MSCOCO-5K image-to-text.

\subsection{Composed and Generative Retrieval}
\label{subsec:rq2}

Table~\ref{tab:main_baselines} compares \method{}-0 and \method{} against all five baselines across generative and composed retrieval. On eight of the nine generative rows, uncalibrated visual queries pull the host pipeline below plain text alone. With zero validation labels, \method{}-0 already beats every baseline across all 13 rows, outperforming the strongest baseline by $4.39$ points on VisRet, $4.61$ points on the 15-setting standalone DAR stream, and $0.43$ points on VisDial-50K. With validation-selected scalars on $\Qval$, full \method{} leads every baseline across all 13 rows, reaching $58.04\%$ on VisDial-50K, adding $6.48$ to $22.06$ R@10 points over the raw pipelines, and surpassing the non-generative counterpart on 12 of 13 rows.

\begin{table}[!t]
\centering
\caption{Net R@10 contribution of unaltered synthesized images before versus after calibration. No-Vis and +Vis denote retrieval without and with synthesized visual queries, where both branches are either uncalibrated or calibrated under the same protocol, and $\Delta$ is their difference.}
\label{tab:marginal_visual}
\footnotesize
\setlength{\tabcolsep}{2.4pt}
\resizebox{\columnwidth}{!}{%
\begin{tabular}{@{}lcccccc@{}}
\toprule
\textbf{Benchmark and Slice} & \multicolumn{3}{c}{\textbf{Uncalibrated Raw}} & \multicolumn{3}{c}{\textbf{Calibrated by \method{}}} \\
\cmidrule(lr){2-4} \cmidrule(lr){5-7}
 & No-Vis & +Vis & $\Delta$ & No-Vis & +Vis & $\Delta$ \\
\midrule
\multicolumn{7}{@{}l}{\emph{Multi-Turn Dialogue Retrieval, DAR}} \\
\rowcolor{oursbg}
\textbf{15-Setting Mean} & 50.94 & 47.04 & \textcolor{dropcol}{$-3.90$} & 56.17 & \best{60.72} & \textcolor{gaincol}{$\bm{+4.55}$} \\
\quad Zero-Label \method{}-0 & 50.94 & 47.04 & \textcolor{dropcol}{$-3.90$} & 55.80 & 59.36 & \textcolor{gaincol}{$\bm{+3.56}$} \\
\quad VisDial-2K, 3 Settings & 81.14 & 82.22 & $+1.08$ & 84.41 & \best{90.26} & \textcolor{gaincol}{$\bm{+5.85}$} \\
\quad VisDial-50K, 9 Settings & 46.83 & 42.33 & \textcolor{dropcol}{$-4.50$} & 52.51 & \best{58.04} & \textcolor{gaincol}{$\bm{+5.53}$} \\
\quad CLIP-L/14, 5 Settings & 46.77 & 39.36 & \textcolor{dropcol}{$-7.41$} & 52.53 & \best{55.56} & \textcolor{gaincol}{$\bm{+3.03}$} \\
\quad SigLIP, 5 Settings & 61.11 & 45.09 & \textcolor{dropcol}{$-16.02$} & 64.08 & \best{65.05} & \textcolor{gaincol}{$\bm{+0.97}$} \\
\midrule
\multicolumn{7}{@{}l}{\emph{Single-Turn and Multi-Generator Text-to-Image}} \\
Diffusion-Bridge, Turn 0 & 92.08 & 83.88 & \textcolor{dropcol}{$-8.20$} & 92.78 & \best{93.38} & \textcolor{gaincol}{$\bm{+0.60}$} \\
CUB-200, 3 Generators & \phantom{0}6.43 & \phantom{0}4.14 & \textcolor{dropcol}{$-2.29$} & 10.12 & \best{10.62} & \textcolor{gaincol}{$\bm{+0.50}$} \\
CIRR-4181, 3 Generators & 53.32 & 44.53 & \textcolor{dropcol}{$-8.79$} & 58.70 & \best{58.93} & \textcolor{gaincol}{$\bm{+0.23}$} \\
\midrule
\multicolumn{7}{@{}l}{\emph{Composed Image Retrieval, IP-CIR}} \\
\rowcolor{oursbg}
\textbf{24-Setting Overall Mean} & 30.88 & 32.89 & $+2.01$ & 35.95 & \best{44.62} & \textcolor{gaincol}{$\bm{+8.67}$} \\
\quad Zero-Label \method{}-0 & 30.88 & 32.89 & $+2.01$ & 35.85 & 43.99 & \textcolor{gaincol}{$\bm{+8.14}$} \\
\quad CIRR-4181, 2 Generators & 61.80 & 63.70 & $+1.90$ & 64.39 & \best{71.62} & \textcolor{gaincol}{$\bm{+7.23}$} \\
\quad FashionIQ-15.4K, 2 Generators & 20.57 & 22.62 & $+2.05$ & 26.47 & \best{35.62} & \textcolor{gaincol}{$\bm{+9.15}$} \\
\bottomrule
\end{tabular}%
}
\end{table}

To test whether synthesized images contribute genuine information beyond calibrating text alone, Table~\ref{tab:marginal_visual} compares retrieval without and with synthesized visual queries when both branches remain uncalibrated versus when both are calibrated. Before calibration, adding generated images consistently degrades text search across dialogue, single-turn, and multi-generator benchmarks, with the steepest collapse on strongly anisotropic encoders, and brings only minor gains in composed search. Once cone geometry is calibrated, the exact same unaltered images deliver consistent net gains above the calibrated non-generative branch across every task family, encoder, and diffusion architecture, even under zero-label \method{}-0, while amplifying the net visual contribution in composed IP-CIR more than fourfold. Because narrow-angle bias stems from the shared vision encoder rather than generation noise or dialogue drift, angular calibration reliably unlocks complementary visual cues across distilled, multi-step, transformer, and image-editing generators alike.

Even on standalone VisRet without text at query time, \method{}-0 closes $22.19$ of the $26.72$-point gap to plain text. Across the 15 DAR settings, standalone visual queries under \method{} jump from $33.39\%$ to $51.83\%$, overtaking raw plain text at $50.94\%$ on their own. Meanwhile, standalone Top-1\% hub share drops from $24.48\%$ to $8.70\%$ under \method{}-0 and $8.71\%$ under \method{}, a relative reduction of $64\%$, while fused DAR ZE falls from $58.69\%$ to $48.88\%$ and $48.74\%$, well below plain text at $56.44\%$.

Comparing the five baselines clarifies why downstream patches cannot replace upstream cone calibration. ABTT strips top collection directions along with axial bias, trailing \method{} by $8.27$ points on VisDial-50K while requiring an index rebuild. The four score normalizers require collection-wide score tables yet leave collapsed query covariances intact, trailing single-vector \method{} by $2.53$ to $5.53$ points on VisDial-50K, with Holm-Bonferroni paired bootstrap confirming $p \le 0.003$ across all 15 headline comparisons. In composed IP-CIR, NNN also penalizes dense neighborhoods around the reference image and suppresses valid local edits, falling behind ABTT on both CIRR-4181 rows, whereas \method{}-0 and \method{} rank first and second throughout.

\begin{table}[!t]
\centering
\caption{Two-stage and zero-label reference-covariance ablations in R@10 percent across native, generative, and composed retrieval, where 24-IP averages all 24 IP-CIR settings. Every variant outputs one unit query vector, and bold marks the best score in each block.}
\label{tab:ablation_budget}
\footnotesize
\setlength{\tabcolsep}{2.8pt}
\resizebox{\columnwidth}{!}{%
\begin{tabular}{@{}lccccc@{}}
\toprule
\textbf{Variant} & \textbf{50K T2I} & \textbf{15-Gen} & \textbf{VisRet} & \textbf{15-DAR} & \textbf{24-IP} \\
\midrule
\multicolumn{6}{@{}l}{\emph{Two-Stage Component Ablation}} \\
Uncalibrated Raw & 46.83 & 33.39 & 65.36 & 47.04 & 32.89 \\
Stage~1 Only, \method{}-0 & 50.97 & 43.22 & 80.07 & 54.43 & 42.17 \\
Full \method{}-0 & 51.86 & 51.69 & \best{87.55} & 59.36 & 43.99 \\
Stage~1 Only, \method{} & 51.73 & 44.27 & 80.67 & 58.85 & 43.47 \\
\rowcolor{oursbg}
\textbf{Full \method{}} & \best{52.51} & \best{51.83} & 87.42 & \best{60.72} & \best{44.62} \\
\midrule
\multicolumn{6}{@{}l}{\emph{Zero-Label Closed-Form Reference Covariance}} \\
Unregularized Identity Whitening & 45.51 & 46.37 & 82.61 & 54.78 & 38.61 \\
Collection Covariance $\hat{\bm{\Sigma}}_C$ & 35.54 & 44.04 & 81.27 & 49.50 & 30.87 \\
\rowcolor{oursbg}
\textbf{Full \method{}-0, Our $\hat{\bm{\Sigma}}_{\mathrm{ref}}$} & \best{51.86} & \best{51.69} & \best{87.55} & \best{59.36} & \best{43.99} \\
\bottomrule
\end{tabular}%
}
\end{table}

\subsection{Ablation and Index Efficiency}
\label{subsec:rq3}

\begin{figure*}[!t]
\centering
\includegraphics[width=\textwidth]{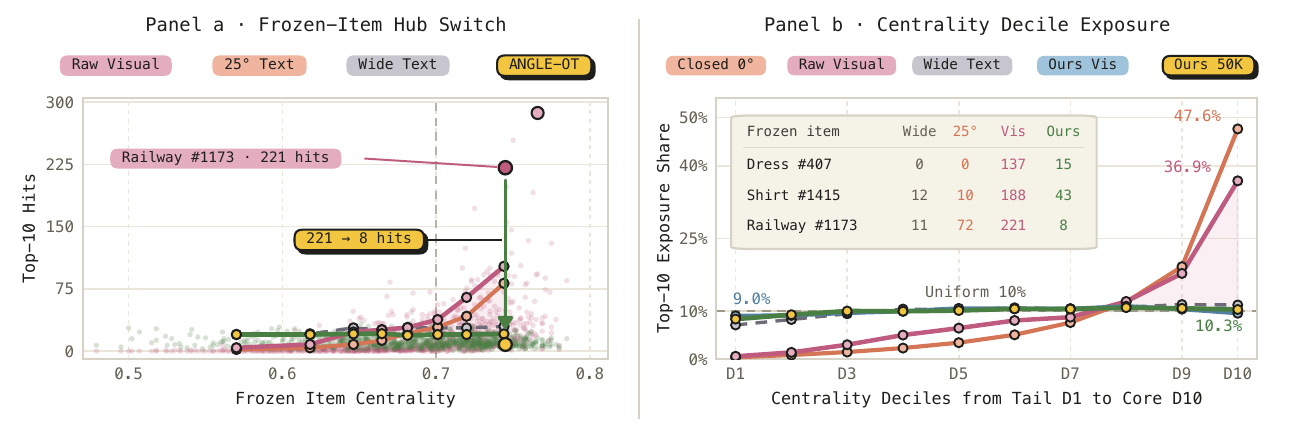}
\caption{Angle-activated hub switch on official evaluation splits. In Panel~a, high-centrality VisDial-2K items remain dormant under wide-angle native text, spike under $25^\circ$ text rotation or raw visual queries, and subside under \method{}. In Panel~b, centrality deciles from tail D1 to core D10 show balanced exposure after calibration including on VisDial-50K, alongside individual hit counts matching Figure~\ref{fig:sec6_cases_drift}.}
\label{fig:sec6_switch_deciles}
\end{figure*}

Table~\ref{tab:ablation_budget} isolates both stages and our choice of reference covariance across native, generative, and composed retrieval. In the top block, Stage~1 angle calibration provides the primary gain under both \method{}-0 and \method{}, confirming that narrow-angle axial bias is the dominant bottleneck. Stage~2 covariance transport adds consistent further gains across all three paradigms, lifting VisDial-50K text-to-image, raising MSCOCO-5K image-to-text under \method{} from $93.01\%$ to $93.35\%$, improving 24-IP to $44.62\%$, and giving large jumps under \method{}-0 on compressed visual streams, lifting standalone DAR queries, denoted 15-Gen, from $43.22\%$ to $51.69\%$ and VisRet from $80.07\%$ to $87.55\%$. In the bottom block, replacing $\hat{\bm{\Sigma}}_{\mathrm{ref}}$ with unregularized identity whitening amplifies inactive noise and drops below raw search on VisDial-50K text-to-image, whereas matching collection covariance $\hat{\bm{\Sigma}}_C$ reinforces shared background clutter and lowers accuracy across every column.

On an NVIDIA~A100 in FP32 over the $50{,}000$-image VisDial-50K pool, exact single-stream search takes $0.16$ to $0.25\,$ms raw and $0.24$ to $0.28\,$ms with full \method{} across our three encoders, adding only $0.03$ to $0.08\,$ms per query. To verify that obtuse queries do not degrade routing in unmodified approximate indexes, we evaluate single-thread CPU FAISS HNSW and IVF-Flat built once over the $50{,}000$ frozen VisDial-50K images. Even when calibrated SigLIP queries on VisDial-50K FLAN DAR sit at an obtuse $95.7^\circ$, \method{} reaches $62.02\%$ R@10 in $0.86\,$ms on HNSW with $98.7\%$ ANN recall@10 and $62.60\%$ on IVF-Flat with $99.4\%$ ANN recall@10, closely tracking $62.79\%$ exact search. By contrast, CSLS reranking 100 HNSW candidates reaches only $50.19\%$ in $0.93\,$ms and caps at $51.16\%$ even under exact full-corpus search, with CLIP-L/14 showing the same pattern at $50.82\%$ R@10 and $97.6\%$ ANN recall@10 for \method{} versus $43.02\%$ for CSLS.
\section{Qualitative and Geometric Analysis}
\label{sec:analysis}

Beyond aggregate accuracy, we examine how cone geometry governs dynamic hub activation, individual two-stage rescues, and progressive drift across denoising and dialogue.

\begin{figure*}[!t]
\centering
\includegraphics[width=\textwidth]{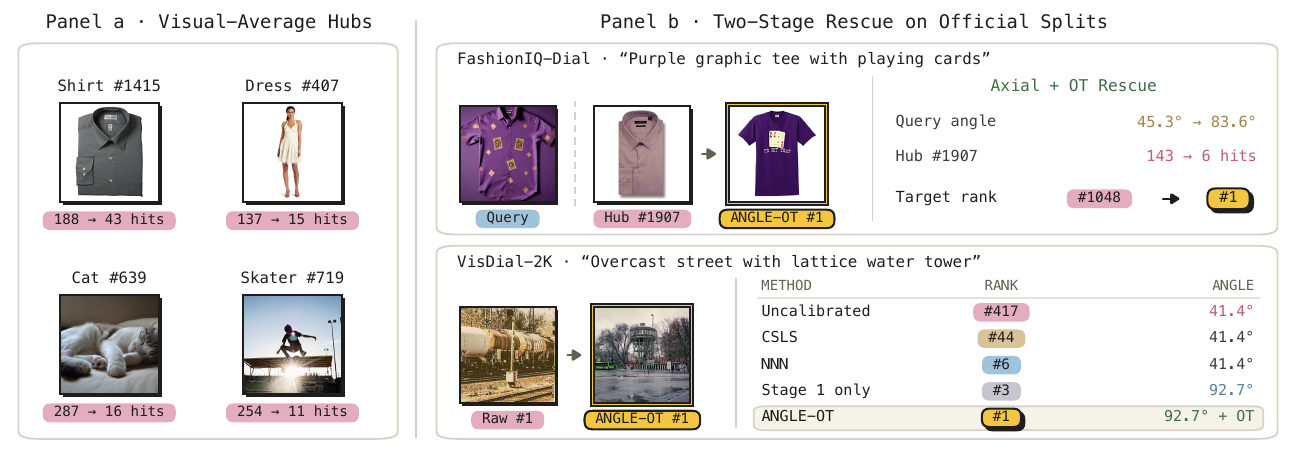}
\caption{Visual hub anatomy and two-stage rescue on official evaluation splits. In Panel~a, dominant narrow-angle hubs act as visual averages across studio fashion and natural scenes. In Panel~b, \method{} rescues a patterned-tee target from rank 1048 to rank 1, while adding Stage~2 lifts a lattice water-tower target from rank 417 to rank 1 where Stage~1 alone, CSLS, and NNN stall at ranks 3, 44, and 6.}
\label{fig:sec6_cases_drift}
\end{figure*}

\subsection{Hubness as an Angle-Activated Switch}
\label{subsec:dynamic_switch}

Classical hubness theory~\citep{dinu2015improving,radovanovic2010hubs} and post-hoc score normalizers treat hubness as a static property of items near density centers. Figure~\ref{fig:sec6_switch_deciles}a instead reveals a dynamic angular switch. With every item embedding, centrality $\alpha_j$, and target held fixed, top-10 hits for items above $\alpha_j = 0.70$ remain low under wide-angle native text, surge under raw visual queries or a rigid $25^\circ$ rotation of the exact same text, and return to the baseline floor under \method{}. The inset in Figure~\ref{fig:sec6_switch_deciles}b captures the same pulse on individual frozen items, where white dress \#407 in FashionIQ-Dial and railway \#1173 in VisDial-2K jump from 0 and 11 top-10 hits under wide-angle text to 137 and 221 hits under raw visual queries, before dropping back to 15 and 8 hits under \method{}.

Sorting the frozen collections across our 15 settings by $\alpha_j$ into ten equal deciles from distinctive tail D1 to generic core D10 in Figure~\ref{fig:sec6_switch_deciles}b shows how sharply corpus-wide exposure flips. Closing text queries to $0^\circ$ suppresses D1 to just $0.4\%$ while concentrating $47.6\%$ of top-10 slots in D10, and raw visual queries on CLIP-L/14 and SigLIP mirror this skew at $0.6\%$ versus $36.9\%$. Under \method{}, calibrated visual queries restore balanced exposure near the uniform $10\%$ line at $9.0\%$ in D1 and $9.5\%$ in D10, with fused VisDial-50K queries similarly balanced at $8.3\%$ in D1 and $10.3\%$ in D10.

This corpus-dependent switch aligns with the angles $\vartheta^*$ selected across the 30 text and generated streams of our 15 DAR settings as predicted in Sections~\ref{subsec:optangle} and~\ref{subsec:stage1}. On compact single-domain VisDial-2K and FashionIQ-Dial, 10 of 12 streams stay at or below $90^\circ$ down to $75^\circ$ and all 12 fall within $94^\circ$, whereas on the $50{,}000$-image VisDial-50K pool, 3 of 18 streams select obtuse angles at $94^\circ$, with zero-label SigLIP reaching $100.5^\circ$, and 6 of 18 select $\omega > 0$ to retain sub-domain localization. A cross-modal hub is therefore not a static defect of an individual item, but a latent property of high-centrality items that remains dormant at wide angles and activates when the modality gap narrows. Eliminating this query-independent axial bonus allows distinctive tail targets to reclaim top ranks, jointly improving accuracy and collection coverage in Tables~\ref{tab:native_bimodal} and~\ref{tab:main_baselines}.

\subsection{Visual Hub Anatomy and Two-Stage Rescue}
\label{subsec:hub_anatomy}

Figure~\ref{fig:sec6_cases_drift}a reveals the visual anatomy of high-centrality hubs. Whether triggered by gap-closed text or narrow-angle visual queries, the exact same generic images dominate top ranks. In fashion, they are plain solid-color shirts and unpatterned dresses shot flat against white studio backgrounds, with centralities near $0.85$. In natural scenes, they are softly lit sleeping cats, backlit silhouettes, and uniform railways. These images crowd top results not because they carry rich semantics, but because they lack distinctive visual traits to pull their embeddings away from $\bm{e}_1$, acting as visual averages of their collections. Targets with bold graphics or sharp textures sit farther from $\bm{e}_1$ and become buried at narrow angles. For a query targeting a purple playing-cards tee in Figure~\ref{fig:sec6_cases_drift}b, Stage~1 alone removes the query-independent axial bonus of plain shirt \#1907 and lifts the target from rank 1048 to rank 3, while full \method{} promotes it to rank 1 and cuts shirt \#1907 from 143 top-10 hits to 6.

Angle calibration alone can still fall short when query covariance is distorted. For overcast lattice water-tower query \#754 in Figure~\ref{fig:sec6_cases_drift}b, covariance collapse onto shared sky and lighting axes leaves fine structural details underweighted, so Stage~1 stops at rank 3 from rank 417 while CSLS and NNN dampen railway hub \#1173 yet stall at ranks 44 and 6 behind smooth-sky distractors. Adding Stage~2 covariance transport restores suppressed structural axes and promotes the true water tower to rank 1. Whereas per-item score penalties merely demote frequent global winners after the fact, reshaping query covariance directly recovers the fine-grained cues needed to separate true targets from secondary background distractors.

\begin{figure*}[!t]
\centering
\includegraphics[width=\textwidth]{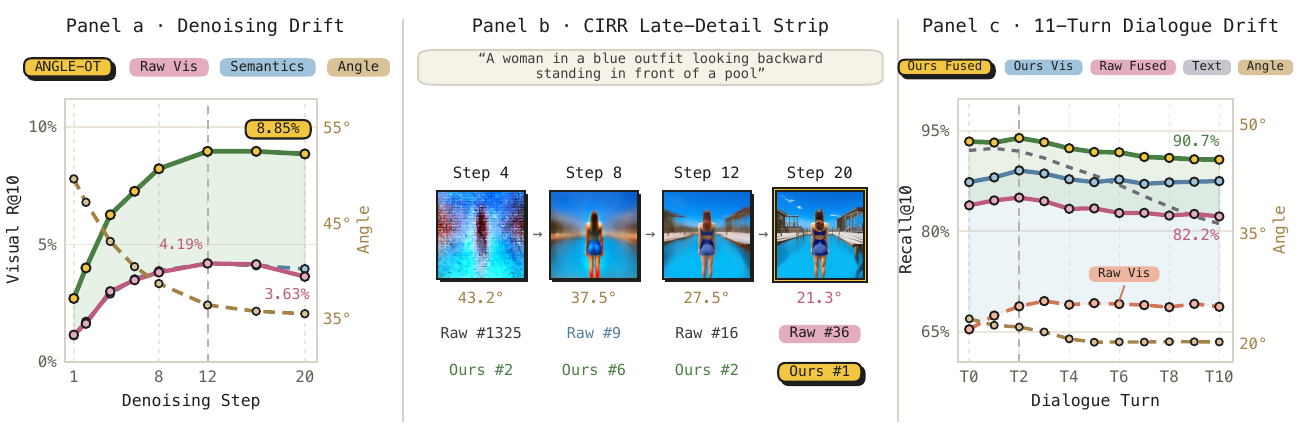}
\caption{Progressive angular drift across denoising and dialogue turns. In Panel~a, on FashionIQ-Dial using standalone SD-2.1 averaged across all three encoders without text fusion, rescaled target semantic similarity plateaus while the visual-query angle $\theta_D$ drops to $35.5^\circ$ and raw R@10 slips from $4.19\%$ to $3.63\%$, whereas \method{} climbs to $8.96\%$ and holds $8.85\%$ at step 20. In Panel~b, after step 8 on CIRR, late detail pulls $\theta_D$ from $37.5^\circ$ to $21.3^\circ$ and drops a raw target from rank 9 to 36, while \method{} reaches rank 1 at step 20. In Panel~c, calibration curbs post-turn-2 fusion erosion across 11 VisDial-2K turns.}
\label{fig:sec6_denoising_drift}
\end{figure*}

\subsection{Progressive Drift and Decoupling Semantics from Geometry}
\label{subsec:progressive_drift}

Richer or more realistic queries often stall or degrade late in diffusion denoising and multi-turn dialogue, a drop commonly blamed on poor fusion weights or hallucination. The continuous trajectories in Figure~\ref{fig:sec6_denoising_drift} expose a geometric cause instead. Once core objects emerge, added studio lighting, sky gradients, water reflections, and accumulated scene context pull query embeddings closer to the visual average axis $\bm{e}_1$. For standalone SD-2.1 queries without text fusion on FashionIQ-Dial in Panel~a, target semantic alignment plateaus by step 12 while the visual-query angle $\theta_D$ keeps shrinking to $35.5^\circ$, dragging raw R@10 down from $4.19\%$ to $3.63\%$ even as \method{} climbs to $8.96\%$ and holds $8.85\%$ at step 20. For a CIRR swimming-pool query in Panel~b, late pavilion and reflection details pull $\theta_D$ down to $21.3^\circ$ and push raw search out of the top 10 from rank 9 to rank 36, whereas \method{} reaches rank 1. Across 11 VisDial-2K turns in Panel~c, calibrating visual queries that collapse near $20^\circ$ curbs post-turn-2 fusion decline and lifts standalone visual search ahead of late-turn plain text.

The remaining failures trace a crisp boundary. Whenever an ambiguous prompt or flawed synthesis omits a defining object or garment pattern, the centered semantic score $S_{\mathrm{sem}}$ itself ranks the true target outside the top 100 in both modalities, and \method{} cannot invent cues absent from the embedding. Cone calibration works not by fabricating missing intent, but by uncovering valid fine-grained semantics already encoded inside the query residual beneath axial bias and covariance distortion. Because semantic richness and inter-modal angle often move in opposite directions as queries approach the target modality, evaluating new alignment objectives or visual synthesis pipelines should disentangle semantic gain from angle-induced hub drift rather than misattributing geometric collapse to alignment failure or generation noise.
\section{Discussion and Conclusion}
\label{sec:conclusion}

Beyond calibrating frozen encoders, our findings reframe what alignment means in cross-modal retrieval. Treating the modality gap as a flaw confuses semantic alignment with matching modality means. Under cone anisotropy, pulling the query mean toward $\bm{e}_1$ breeds global hubness rather than better ranking, so effective retrieval should align semantic variation orthogonal to $\bm{e}_1$ while maintaining an adaptive polar angle $\vartheta^*$ relative to $\bm{e}_1$. Retrieval-oriented contrastive training should therefore avoid blindly shrinking centroid distance $\|\bm{\mu}_Q - \bm{\mu}_C\|_2$, which entangles cone concentration with angle, and instead curb intra-cone anisotropy or preserve an inter-modal angular margin. Visual generators trained for search should likewise prioritize distinctive target attributes over photorealistic lighting and background polish that pull embeddings toward the collection mean. Unlocking strong gains over calibrated text from unaltered synthesized images confirms that narrow-angle geometry, rather than weak synthesis, was preventing cross-modal pipelines from utilizing visual cues.

\textbf{Limitations and Future Work.}
Because our affine map is estimated offline from an unlabeled calibration set to keep single-vector indexes untouched, it removes global axial and covariance distortions rather than isolated local near-duplicate clusters. Updating the transform online for streaming query drift, pairing calibrated search with lightweight local reranking, and extending cone calibration to larger collections, additional modalities, and multi-vector retrievers remain promising next steps.

In summary, our exact cosine decomposition links the modality gap to hubness through $\cos^2\theta$, revealing that hubness acts as an angle-activated switch and that optimal retrieval sits at neither $0^\circ$ nor a fixed $90^\circ$. \method{} folds polar angle steering and rotation-free covariance transport into a single unit query vector without training, lifting accuracy and tail exposure across 90 cross-modal settings while leaving encoders and indexes untouched. Cross-modal retrieval should calibrate the modality gap rather than close it.

\bibliographystyle{ACM-Reference-Format}
\bibliography{references}

\end{document}